\documentclass[twocolumn]{aastex631}
\usepackage{amsmath}
\makeatletter
\long\def\frontmatter@title@above{\vspace*{-\headsep}\vspace*{\headheight}\par\vspace*{0.3in}}
\makeatother
\hypersetup{pdftitle={One acceleration scale under correlated rotation-curve noise: hierarchical inference from SPARC}, pdfauthor={Mikhael da Silva}}
\newcommand{\NQone}{93}
\newcommand{\NampDetected}{52}
\newcommand{\NbulgeBase}{31}

\newcommand{\NfailEfe}{11}
\newcommand{\NgalAll}{175}
\newcommand{\NgalBase}{153}
\newcommand{\NhighSB}{21}
\newcommand{\Nhubble}{83}
\newcommand{\NlongCurves}{58}
\newcommand{\NlowInc}{12}
\newcommand{\NlowSB}{49}
\newcommand{\Noos}{122}
\newcommand{\NptsAll}{3391}
\newcommand{\NptsBase}{3168}
\newcommand{\NqThree}{12}
\newcommand{\Ntrgb}{42}
\newcommand{\aHighSB}{1.41}
\newcommand{\aLowSB}{0.60}
\newcommand{\aMidHi}{1.09}
\newcommand{\aMidLo}{0.98}
\newcommand{\aSingleSimpleGp}{1.09}
\newcommand{\aSingleSimpleInd}{0.86}
\newcommand{\ampHi}{14.6}
\newcommand{\ampLo}{0.8}
\newcommand{\ampLong}{8.1}
\newcommand{\ampMed}{5.1}

\newcommand{\azEfaSimple}{0.92 and 0.89}

\newcommand{\azEfbSimple}{0.46 and 0.46}

\newcommand{\azGp}{0.95}

\newcommand{\azNulEfe}{1.75 and 2.04}

\newcommand{\azSimple}{0.96}

\newcommand{\azhiGp}{1.00}

\newcommand{\azloGp}{0.89}

\newcommand{\azmaxMgpInd}{1.11}

\newcommand{\azmaxMindInd}{1.22}

\newcommand{\azminMgpInd}{0.98}

\newcommand{\azminMindInd}{1.20}

\newcommand{\betAbsMaxMind}{0.012}

\newcommand{\betEfe}{{+}0.07}
\newcommand{\betFloor}{{+}0.13}
\newcommand{\betGp}{{+}0.15}

\newcommand{\betInd}{{+}0.16}

\newcommand{\betQone}{{+}0.08}
\newcommand{\betRobMax}{0.22}
\newcommand{\betRobMin}{0.08}
\newcommand{\betSimple}{{+}0.15}

\newcommand{\betStandard}{{+}0.17}
\newcommand{\betTrgb}{{+}0.22}

\newcommand{\beterrEfe}{0.04}
\newcommand{\beterrFloor}{0.04}
\newcommand{\beterrGp}{0.03}

\newcommand{\beterrInd}{0.05}

\newcommand{\beterrQone}{0.04}
\newcommand{\beterrSimple}{0.03}

\newcommand{\beterrStandard}{0.03}
\newcommand{\beterrTrgb}{0.06}

\newcommand{\betmEfaSimple}{$+0.02$ and 0.00}

\newcommand{\betmEfbSimple}{$+0.11$ and $+0.03$}
\newcommand{\betmNulEfe}{$-0.07$ and $-0.04$}

\newcommand{\chiGp}{281}
\newcommand{\chiInd}{2679}

\newcommand{\coverMgpInd}{0.44}

\newcommand{\dofGp}{86}
\newcommand{\dofInd}{117}
\newcommand{\eMedNull}{0.074 and 0.078}

\newcommand{\efeNullBias}{{-}0.06}
\newcommand{\ellHi}{4.3}
\newcommand{\ellLo}{0.7}
\newcommand{\ellLong}{2.5}
\newcommand{\ellMed}{1.9}

\newcommand{\essmedGp}{6259}

\newcommand{\essminGp}{1040}

\newcommand{\evDecGp}{13}
\newcommand{\evDecInd}{73}

\newcommand{\evFlips}{29}

\newcommand{\evMGp}{83}
\newcommand{\evMInd}{56}

\newcommand{\evNGp}{70}
\newcommand{\evNInd}{97}

\newcommand{\evSumGp}{{+}18}
\newcommand{\evSumInd}{{-}1213}

\newcommand{\evUndGp}{64}

\newcommand{\floorMed}{1.5}
\newcommand{\foutGp}{0.02}
\newcommand{\fracUpsLow}{39}

\newcommand{\gasFracLow}{0.77}
\newcommand{\mcEssMin}{1820}
\newcommand{\mcGpMaxDiff}{0.01}
\newcommand{\mcGpN}{20}

\newcommand{\mcGpWidthHi}{1.00}
\newcommand{\mcGpWidthLo}{0.91}
\newcommand{\mcMaxDiff}{0.02}
\newcommand{\mcN}{153}
\newcommand{\mcRhatGood}{132}
\newcommand{\mcRhatMax}{1.06}
\newcommand{\nInjAbove}{3}
\newcommand{\nMgpGp}{10}

\newcommand{\nMgpsGp}{10}

\newcommand{\nNullSlope}{19}

\newcommand{\nullSlopeMax}{0.043}
\newcommand{\nullSlopeMean}{{+}0.013}
\newcommand{\nullSlopeSd}{0.016}

\newcommand{\oosDecGp}{6}
\newcommand{\oosDecInd}{48}

\newcommand{\oosMGp}{63}

\newcommand{\oosNGp}{59}

\newcommand{\sdmedInd}{0.50}
\newcommand{\shaCurves}{0a80cc907148}
\newcommand{\shaTable}{5aa0501f6b0d}

\newcommand{\sigEfe}{0.11}
\newcommand{\sigExcess}{0.18}
\newcommand{\sigFloor}{0.31}
\newcommand{\sigGp}{0.19}
\newcommand{\sigGpOut}{0.18}

\newcommand{\sigInd}{0.41}

\newcommand{\sigRobMax}{0.24}
\newcommand{\sigRobMin}{0.16}

\newcommand{\sighiGp}{0.22}

\newcommand{\sighiInd}{0.44}

\newcommand{\sigloGp}{0.17}

\newcommand{\sigloInd}{0.38}

\newcommand{\sigmEfaSimple}{0.05 and 0.09}

\newcommand{\sigmEfbSimple}{0.18 and 0.18}

\newcommand{\sigmaxMgpGp}{0.13}
\newcommand{\sigmaxMgpInd}{0.52}
\newcommand{\sigmaxMgpsGp}{0.24}

\newcommand{\sigmaxMwaveGp}{0.04}

\newcommand{\sigmedMgpGp}{0.06}

\newcommand{\sigminMgpGp}{0.03}
\newcommand{\sigminMgpInd}{0.38}
\newcommand{\sigminMgpsGp}{0.16}

\newcommand{\signfGp}{0.24}

\newcommand{\signfMaxMind}{0.06}

\newcommand{\slopeSignif}{3.8}

\newcommand{\upsLow}{0.36}
\newcommand{\upsSlope}{{-}0.02}
\newcommand{\upsSlopeErr}{0.02}

\newcommand{\azero}{a_0}
\newcommand{\aunit}{10^{-10}\,\mathrm{m\,s^{-2}}}
\newcommand{\kms}{\mathrm{km\,s^{-1}}}
\newcommand{\sigint}{\sigma_{\rm int}}
\newcommand{\Lsun}{L_\odot}

\shorttitle{One acceleration scale under correlated noise}
\shortauthors{da Silva}

\begin{document}

\title{One acceleration scale under correlated rotation-curve noise: hierarchical inference from SPARC}

\correspondingauthor{Mikhael da Silva}
\email{magengmikhaeldasilva@gmail.com}

\author[0009-0002-4029-9628]{Mikhael da Silva}
\affiliation{Independent Researcher}

\begin{abstract}
Whether disk galaxies share a single acceleration scale $\azero$ has been tested by fitting $\azero$ galaxy by galaxy, with conflicting answers. Those fits treat the published rotation-curve errors as independent. Here the SPARC rotation curves are refitted with a free $\azero$ under three noise models (independent errors, a fitted error floor, and a Gaussian-process covariance between neighbouring radii), and the population mean, intrinsic scatter and surface-brightness dependence of $\azero$ are inferred hierarchically for \NgalBase{} galaxies. The intrinsic scatter of $\log_{10}\azero$ falls from \sigInd{} dex with independent errors to \sigGp{} dex with correlated noise. Mock curves with a universal $\azero$ and the fitted correlations, analysed with independent errors, return a spurious scatter of \sigminMgpInd--\sigmaxMgpInd{} dex, enough to account for earlier claims of a non-universal scale. The same change of noise model removes the galaxy-by-galaxy verdicts between MOND and NFW haloes: the number of galaxies with a decisive Bayes factor drops from \evDecInd{} to \evDecGp, and an out-of-sample test agrees. Two features survive. The remaining \sigGp{} dex exceeds the scatter recovered from all \nMgpGp{} universal-$\azero$ mocks and matches mocks with 0.15 dex of injected scatter, and $\azero$ increases with surface brightness with slope $\beta=\betGp\pm\beterrGp$ dex per dex, \slopeSignif$\sigma$ from the mock distribution and driven by galaxies fainter than about $30\,\Lsun\,\mathrm{pc^{-2}}$. Neither a uniform nor a free per-galaxy external field reproduces these features, and stellar mass-to-light ratios cannot absorb them because the galaxies concerned are gas dominated. The corresponding conclusions of an earlier paper are corrected.
\end{abstract}


\section{Introduction} \label{sec:intro}

The radial acceleration relation ties the centripetal acceleration observed in disk galaxies, $g_{\rm obs}=V_{\rm obs}^2/R$, to the Newtonian acceleration of their baryons, $g_{\rm bar}$, through a function with one scale, $\azero\approx10^{-10}\,\mathrm{m\,s^{-2}}$ \citep{mcgaugh2016,lelli2017}. In Milgromian dynamics \citep[MOND;][]{milgrom1983,famaey2012} that scale is a constant of nature, so it must be the same in every galaxy. In a dark-matter universe it is an emergent regularity and need not be.

The most direct test is to fit $\azero$ separately in each galaxy and ask whether the values agree. Applied to the Spitzer Photometry and Accurate Rotation Curves sample \citep[SPARC;][]{lelli2016}, the test has returned opposite verdicts. \citet{rodrigues2018} and \citet{marra2020} found per-galaxy posteriors that are mutually inconsistent and concluded against a fundamental scale. \citet{chang2019} found that marginalising over the nuisance parameters broadens the posteriors and reduces the inconsistency without removing it. \citet{mcgaugh2018} and \citet{kroupa2018} replied that the spread reflects degeneracies with nuisance parameters and unreliable formal errors, and \citet{li2018} showed that fits with a fixed scale leave very small residuals. \citet{li2021} made the methodological point sharply: the same procedure applied to Newton's constant also returns a wide distribution, so the procedure, not the constant, is at fault. \citet{desmond2023} inferred a single global $\azero$ jointly with all galaxy parameters and found a small intrinsic scatter about the relation, conditional on the SPARC error model.

That condition is the open issue. Every analysis above takes the published velocity uncertainties as independent between radii. They are not: neighbouring rings of a tilted-ring fit share beam, warp and non-circular-motion systematics. \citet{posti2022} proposed to marginalise over a parametric covariance between radii, \citet{oman2024} applied the idea to the Milky Way, and \citet{chase2026} showed for 134 SPARC galaxies that doing so removes most of the statistical preference for cored over cuspy haloes. No analysis known to the author has put the universality of $\azero$, or the comparison between MOND and dark-matter haloes, through such a likelihood.

This paper does so. The per-galaxy posteriors of $\azero$ are obtained under three noise models and combined in a population model with a mean, an intrinsic scatter and a dependence on surface brightness. Mock data with a known universal $\azero$ pass through the same pipeline, which separates what the method produces by itself from what the data require. The same machinery gives Bayes factors and out-of-sample predictions for MOND against NFW haloes.

The work also corrects an earlier paper \citep[][hereafter Paper~I]{dasilva2026}. Paper~I fitted the same sample with independent errors, found a per-galaxy spread of $\azero$ of about half a dex that correlates with surface brightness, attributed it to nuisance-parameter degeneracies, and compared MOND with NFW haloes by counting galaxies on either side of an information criterion. Sections~\ref{sec:a0} and \ref{sec:modelcomp} show that the spread is mostly a product of the independent-error likelihood, that the degeneracy argument does not explain it, and that the counts do not survive a realistic noise model.

Section~\ref{sec:data} describes the data, Section~\ref{sec:methods} the models and inference, and Section~\ref{sec:validation} the mock tests. Results follow in Section~\ref{sec:results} and are discussed in Section~\ref{sec:discussion}.

\section{Data} \label{sec:data}

SPARC \citep{lelli2016} provides H\,{\sc i}/H$\alpha$ rotation curves and $3.6\,\mu$m photometry for \NgalAll{} late-type galaxies, \NptsAll{} velocity measurements in total. For each galaxy the database gives the observed velocity $V_{\rm obs}(R)$ with uncertainty $\delta V$, the Newtonian velocity contributions of gas, stellar disk and bulge ($V_{\rm gas}$, $V_{\rm disk}$, $V_{\rm bul}$) for a stellar mass-to-light ratio of unity, the distance $D_0$ and inclination $i_0$ with uncertainties, the effective surface brightness $\Sigma_{\rm eff}$, and a quality flag $Q$. The master table and the rotation-curve archive were taken from the SPARC website; their SHA-256 checksums begin \texttt{\shaTable} and \texttt{\shaCurves}.

The baseline sample excludes the \NqThree{} galaxies with $Q=3$ and the \NlowInc{} with $i_0<30^\circ$, the galaxy cuts of \citet{mcgaugh2016}. It contains \NgalBase{} galaxies and \NptsBase{} points; \NbulgeBase{} galaxies have a bulge, \Ntrgb{} have distances from the tip of the red giant branch or Cepheids, and \Nhubble{} have Hubble-flow distances. No individual velocity point is removed. Results for all \NgalAll{} galaxies are given in Appendix~\ref{app:robust}.

\section{Methods} \label{sec:methods}

\subsection{Galaxy model} \label{sec:galaxy}

The baryonic contribution to the circular velocity at radius $R'=dR$ is
\begin{equation}
V_{\rm bar}^2 = d\left(\Upsilon_{\rm d}V_{\rm disk}^2+\Upsilon_{\rm b}V_{\rm bul}^2+\Upsilon_{\rm g}V_{\rm gas}|V_{\rm gas}|\right),
\end{equation}
where $d=D/D_0$ rescales the distance, $\Upsilon_{\rm d}$ and $\Upsilon_{\rm b}$ are the disk and bulge mass-to-light ratios at $3.6\,\mu$m, and $\Upsilon_{\rm g}$ rescales the gas mass. The priors follow \citet{li2018} and \citet{chae2020}: lognormal in $\Upsilon_{\rm d}$ and $\Upsilon_{\rm b}$ with medians 0.5 and 0.7 and width 0.1 dex, lognormal in $\Upsilon_{\rm g}$ with median 1 and width 0.04 dex, lognormal in $d$ with width $\log_{10}(1+\delta D/D_0)$, and Gaussian in the inclination $i$ about $i_0$ with the catalogued uncertainty, truncated to $5^\circ\le i\le90^\circ$. The lognormal priors are truncated at bounds far outside their widths ($-1.5\le\log_{10}\Upsilon_{\rm d,b}\le1$, $|\log_{10}\Upsilon_{\rm g}|\le0.3$, $|\log_{10}d|\le0.6$).

\subsection{Dynamics} \label{sec:dynamics}

In MOND the model velocity is $V_{\rm mod}^2=\nu(y)\,V_{\rm bar}^2$ with $y=g_{\rm bar}/\azero$ and $g_{\rm bar}=|V_{\rm bar}^2|/R'$. The baseline interpolating function is that of \citet{mcgaugh2016},
\begin{equation}
\nu(y)=\left[1-\exp\left(-\sqrt{y}\right)\right]^{-1}.
\end{equation}
Two alternatives are the ``simple'' function \citep{famaey2005}, $\nu=\tfrac12+\sqrt{\tfrac14+y^{-1}}$, and the ``standard'' function, $\nu=\left[\tfrac12+\sqrt{\tfrac14+y^{-2}}\right]^{1/2}$. The external field effect is modelled as in \citet{chae2020},
\begin{equation}
\nu_e(y)=\frac12-\frac{A_e}{y}+\sqrt{\left(\frac12-\frac{A_e}{y}\right)^2+\frac{B_e}{y}},
\end{equation}
with $A_e=e(1+e/2)/(1+e)$, $B_e=1+e$ and $e=g_{\rm ext}/\azero$, which reduces to the simple function for $e=0$. In the fits $\log_{10}\azero$ has a flat prior between $-12$ and $-8$ (in $\mathrm{m\,s^{-2}}$), and $e$, when free, a flat prior between 0 and 0.5 for each galaxy.

For the model comparison of Section~\ref{sec:modelcomp} the MOND model has $\azero$ fixed at $1.2\times\aunit$, and the dark-matter model is an NFW halo \citep{navarro1997} added to the baryons, with virial velocity $V_{200}$ and concentration $c$. The halo priors are cosmological, in the spirit of \citet{li2020}: $\log_{10}c$ is Gaussian about the relation of \citet{dutton2014} with width 0.11 dex, and $\log_{10}V_{200}$ is Gaussian with width 0.1 dex about the value that the stellar-to-halo mass relation of \citet{moster2013} assigns to the catalogued luminosity at $\Upsilon_{\rm d}=0.5$. Virial quantities use $H_0=73\,\kms\,\mathrm{Mpc^{-1}}$, the SPARC distance scale.

\subsection{Noise models} \label{sec:noise}

The model predicts the observed velocity as $V_{\rm mod}\sin i/\sin i_0$, and the likelihood of the $N$ points of a galaxy is Gaussian in the residuals $\mathbf{r}=\mathbf{V}_{\rm obs}-\mathbf{V}_{\rm mod}\sin i/\sin i_0$,
\begin{equation}
\ln\mathcal{L}=-\tfrac12\mathbf{r}^{\rm T}\mathsf{K}^{-1}\mathbf{r}-\tfrac12\ln\det\mathsf{K}-\tfrac{N}{2}\ln2\pi .
\end{equation}
Three covariance matrices are used:
\begin{eqnarray}
\text{independent:}\quad K_{jk} &=& \delta V_j^2\,\delta_{jk},\\
\text{error floor:}\quad K_{jk} &=& (\delta V_j^2+s^2)\,\delta_{jk},\\
\text{correlated:}\quad K_{jk} &=& \delta V_j^2\,\delta_{jk}+A^2e^{-(R_j-R_k)^2/2\ell^2}.
\end{eqnarray}
The first is the likelihood of Paper~I and of the per-galaxy analyses cited in Section~\ref{sec:intro}. The third is the squared-exponential kernel of \citet{posti2022}. The floor $s$ and the amplitude $A$ have log-uniform priors, $s$ between 0.1 and $100\,\kms$ and $A$ between 0.1 and $50\,\kms$; the length $\ell$ is log-uniform between a tenth of the median radial spacing and half the last measured radius. For $\ell$ below the spacing the kernel acts as an error floor, so the correlated model contains the second. Each galaxy has its own noise parameters.

\subsection{Per-galaxy posteriors} \label{sec:sampler}

Each posterior has between five and nine parameters. It is sampled by adaptive importance sampling: a multivariate Student-$t$ proposal with five degrees of freedom is started at the posterior mode, adapted over eleven rounds on tempered weights, and used at unit temperature to draw $3\times10^4$ weighted samples, which also give the marginal likelihood. The diagnostic is the effective sample size of the final round; a fit is accepted above 1000 and otherwise repeated with $10^5$ samples and a heavier-tailed proposal. All \NgalBase{} baseline fits pass under each of the three noise models (minimum effective sample size \essminGp{} and median \essmedGp{} for correlated noise).

As a cross-check the independent-error posteriors were also sampled with the affine-invariant ensemble sampler \texttt{emcee} \citep{foreman2013}, with 48 walkers and 5000 steps, tripled when the rank-normalised split $\hat R$ exceeded 1.01. The medians of $\log_{10}\azero$ from the two samplers agree within \mcMaxDiff{} dex for all \mcN{} galaxies. The ensemble chains reach $\hat R\le1.01$ in \mcRhatGood{} galaxies, with a maximum of \mcRhatMax{} and a minimum effective sample size of \mcEssMin. The same comparison under correlated noise, for \mcGpN{} galaxies drawn at random among those with at most 40 points, gives medians that agree within \mcGpMaxDiff{} dex and 68\% widths whose ratio lies between \mcGpWidthLo{} and \mcGpWidthHi.

\subsection{Population model} \label{sec:population}

The acceleration scales of the galaxies are modelled as draws from
\begin{equation}
\log_{10}a_{0,g}\sim\mathcal{N}\left(\mu+\beta\,\Delta x_g,\ \sigint^2\right),
\end{equation}
where $\Delta x_g$ is $\log_{10}\Sigma_{\rm eff}$ of galaxy $g$ minus the sample mean. A universal scale corresponds to $\sigint=0$ and $\beta=0$. Because the per-galaxy prior on $\log_{10}\azero$ is flat, the marginal posterior $p_g$ of each galaxy is proportional to its marginal likelihood, and the population likelihood is \citep{hogg2010}
\begin{equation}
\mathcal{L}=\prod_g\int p_g(x)\,\mathcal{N}\left(x\,|\,\mu+\beta\Delta x_g,\sigint^2\right)dx .
\end{equation}
The integral is evaluated on histograms of the weighted samples with 0.02 dex bins. The priors are flat ($-11\le\mu\le-9$, $|\beta|\le1$, $0\le\sigint\le1.5$ dex) and the three parameters are sampled with \texttt{emcee}. Throughout, $\azero$ quoted for the population is $10^{\mu}$, the value at the mean surface brightness of the sample; intervals are 68\% unless stated.

\section{Validation with mock data} \label{sec:validation}

Mock rotation curves were built on the radii, published errors and baryonic models of the \NgalBase{} baseline galaxies. Nuisance parameters were drawn from their priors and the velocities computed with a universal $\azero=1.2\times\aunit$. Three noise recipes were used: the published errors alone; those errors plus a correlated term with the amplitude and length fitted to the real galaxy (Section~\ref{sec:noiseres}); and those errors plus a coherent sinusoid of 2--8\% of the peak velocity, a perturbation that the fitted kernel does not contain. A fourth set adds 0.15 dex of Gaussian scatter in $\log_{10}\azero$ to the correlated recipe. The mocks are used only to calibrate the method; no mock quantity enters the results for real galaxies.

\begin{deluxetable*}{llccccccc}
\tablecaption{Recovery of population parameters from mock data with $\azero=1.2\times\aunit$ \label{tab:mocks}}
\tablehead{\colhead{Noise in the mock} & \colhead{Injected $\sigint$} & \colhead{Noise in the fit} & \colhead{Runs} & \colhead{$\azero$} & \colhead{Median $\sigint$} & \colhead{Range of $\sigint$} & \colhead{Range of $\beta$} & \colhead{Coverage}\\
\colhead{} & \colhead{(dex)} & \colhead{} & \colhead{} & \colhead{($\aunit$)} & \colhead{(dex)} & \colhead{(dex)} & \colhead{} & \colhead{}}
\startdata
published errors only & 0 & independent & 3 & 1.20--1.22 & 0.02 & 0.01--0.03 & $-0.01$ to 0.00 & 0.68 \\
published errors only & 0 & correlated & 3 & 1.19--1.21 & 0.02 & 0.01--0.03 & $-0.01$ to 0.00 & 0.70 \\
correlated & 0 & independent & 3 & 0.98--1.11 & 0.43 & 0.38--0.52 & $-0.08$ to $+0.05$ & 0.44 \\
correlated & 0 & correlated & 10 & 1.15--1.29 & 0.06 & 0.03--0.13 & $-0.01$ to $+0.04$ & 0.65 \\
sinusoid & 0 & independent & 3 & 1.13--1.24 & 0.27 & 0.21--0.30 & $+0.04$ to $+0.05$ & 0.52 \\
sinusoid & 0 & correlated & 6 & 1.14--1.24 & 0.02 & 0.02--0.04 & 0.00 to $+0.04$ & 0.72 \\
correlated & 0.15 & correlated & 10 & 1.07--1.25 & 0.17 & 0.16--0.24 & $-0.04$ to $+0.07$ & 0.66 \\

\enddata
\tablecomments{Each run is one realisation of all \NgalBase{} galaxies. $\sigint$ and $\beta$ are posterior medians; $\azero$ is the range of $10^\mu$ over runs. Coverage is the fraction of galaxies whose 68\% interval of $\log_{10}\azero$ contains the true value, averaged over runs.}
\end{deluxetable*}

\begin{figure*}[t!]
\centering
\includegraphics[width=0.95\textwidth]{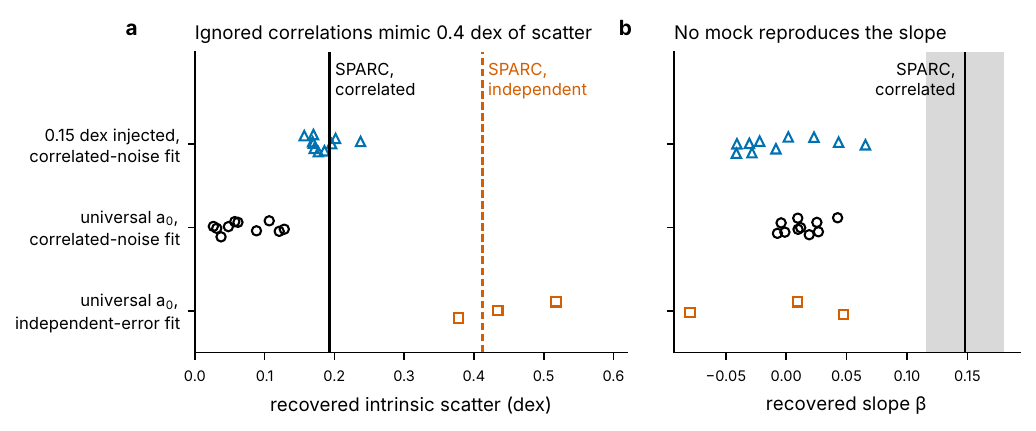}
\caption{Population parameters recovered from mock data in which every galaxy has $\azero=1.2\times\aunit$ (squares and circles) or in which 0.15 dex of scatter was injected (triangles). Each symbol is one realisation of the \NgalBase{}-galaxy sample; vertical positions are jittered. (a) Intrinsic scatter. Vertical lines mark the values measured in SPARC with independent errors (dashed) and with correlated noise (solid). (b) Slope with surface brightness. The line and band mark the SPARC value under correlated noise and its 68\% interval. All mock noise is correlated, with the amplitudes and lengths fitted to the real galaxies. \label{fig:mocks}}
\end{figure*}

Table~\ref{tab:mocks} and Figure~\ref{fig:mocks} give the outcome. When the noise in the mock matches the published errors the pipeline is unbiased: $\azero$ is recovered at \azminMindInd--\azmaxMindInd, the 95\% upper limit on $\sigint$ stays below \signfMaxMind{} dex and $|\beta|\le\betAbsMaxMind$. When the mock contains correlated noise and the fit assumes independent errors, the recovered scatter is \sigminMgpInd--\sigmaxMgpInd{} dex although the true scatter is zero, $\azero$ is biased low (\azminMgpInd--\azmaxMgpInd), and only \coverMgpInd{} of the 68\% intervals contain the truth. The correlated-noise fit removes the bias in $\azero$ but leaves a floor in the scatter: over \nMgpGp{} realisations the recovered $\sigint$ ranges from \sigminMgpGp{} to \sigmaxMgpGp{} dex with median \sigmedMgpGp. The injected 0.15 dex is recovered as \sigminMgpsGp--\sigmaxMgpsGp{} dex. The sinusoidal perturbation is absorbed by the kernel ($\sigint\le\sigmaxMwaveGp$ dex).

The slope is not generated by the method. Over the \nNullSlope{} runs without injected scatter that were fitted with correlated noise, $\beta$ has mean $\nullSlopeMean$, standard deviation \nullSlopeSd{} and maximum \nullSlopeMax.

\section{Results} \label{sec:results}

\subsection{Correlated noise is present} \label{sec:noiseres}

\begin{figure*}[t!]
\centering
\includegraphics[width=0.95\textwidth]{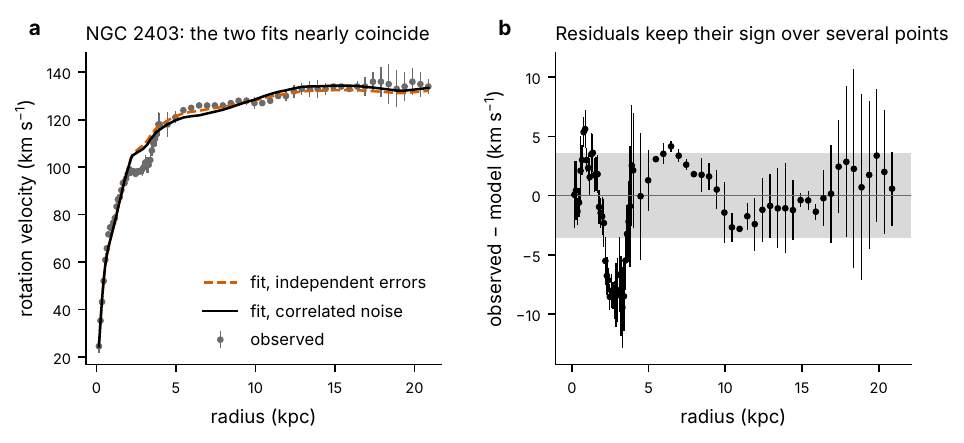}
\caption{NGC~2403 as an example. (a) Observed rotation curve with published errors and the posterior-median MOND model (free $\azero$) under independent errors and under correlated noise. (b) Residuals from the correlated-noise model. The grey band is plus and minus the posterior-median amplitude $A$ of the correlated term. \label{fig:example}}
\end{figure*}

Figure~\ref{fig:example} shows one galaxy. The model curves under independent and correlated noise nearly coincide, but the residuals keep their sign over runs of several points, which independent errors cannot produce. Across the baseline sample the posterior-median amplitude $A$ has a median of $\ampMed\,\kms$ (16th--84th percentiles over galaxies \ampLo--\ampHi) and the length $\ell$ a median of \ellMed{} kpc (\ellLo--\ellHi). For the \NlongCurves{} curves with at least 20 points, where both are best constrained, the medians are $\ampLong\,\kms$ and \ellLong{} kpc, and the 16th percentile of $A$ exceeds $1\,\kms$ in \NampDetected{} of them. These are below the values of about $20\,\kms$ and 5 kpc that \citet{chase2026} report as upper limits for halo fits. The fitted error floor has a median of $\floorMed\,\kms$.

\subsection{The acceleration scale} \label{sec:a0}

\begin{deluxetable*}{lccccc}
\tablecaption{Population parameters of the acceleration scale for the \NgalBase{} baseline galaxies \label{tab:population}}
\tablehead{\colhead{Model} & \colhead{$\azero$ at mean $\Sigma_{\rm eff}$} & \colhead{$\sigint$} & \colhead{95\% limit on $\sigint$} & \colhead{$\beta$} & \colhead{Accepted fits}\\
\colhead{} & \colhead{($\aunit$)} & \colhead{(dex)} & \colhead{(dex)} & \colhead{(dex per dex)} & \colhead{}}
\startdata
Independent errors & $0.83_{-0.07}^{+0.07}$ & $0.41_{-0.03}^{+0.03}$ & 0.47 & $+0.16\pm0.05$ & 153 \\
Error floor & $0.87_{-0.06}^{+0.06}$ & $0.31_{-0.03}^{+0.03}$ & 0.36 & $+0.13\pm0.04$ & 153 \\
Correlated noise & $0.95_{-0.06}^{+0.06}$ & $0.19_{-0.03}^{+0.03}$ & 0.24 & $+0.15\pm0.03$ & 153 \\
Correlated, simple function & $0.96_{-0.06}^{+0.06}$ & $0.19_{-0.03}^{+0.03}$ & 0.23 & $+0.15\pm0.03$ & 153 \\
Correlated, standard function & $1.25_{-0.07}^{+0.07}$ & $0.19_{-0.02}^{+0.03}$ & 0.23 & $+0.17\pm0.03$ & 150 \\
Correlated, free external field & $1.81_{-0.13}^{+0.13}$ & $0.11_{-0.04}^{+0.04}$ & 0.17 & $+0.07\pm0.04$ & 142 \\

\enddata
\tablecomments{The first three rows use the interpolating function of \citet{mcgaugh2016}. Accepted fits are per-galaxy posteriors with an effective sample size above 1000; all \NgalBase{} posteriors enter the population fit. The last row is biased by its prior (Section~\ref{sec:efe}).}
\end{deluxetable*}

\begin{figure*}[t!]
\centering
\includegraphics[width=0.95\textwidth]{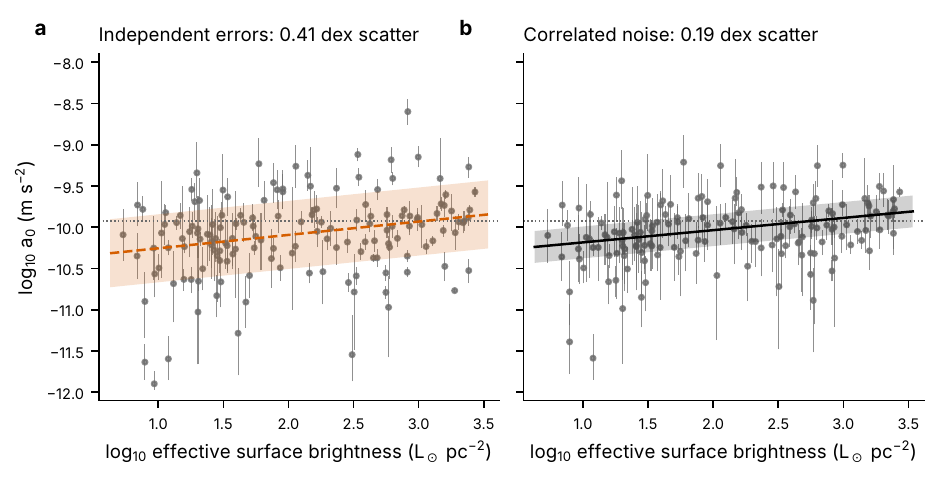}
\caption{Acceleration scale of each baseline galaxy (posterior median and 68\% interval) against effective surface brightness, for fits with (a) independent errors and (b) correlated noise. The line is the population mean $\mu+\beta\Delta x$ and the band its intrinsic scatter $\pm\sigint$, both at their posterior medians. The dotted line marks $1.2\times\aunit$. \label{fig:a0sb}}
\end{figure*}

\begin{figure*}[t!]
\centering
\includegraphics[width=0.9\textwidth]{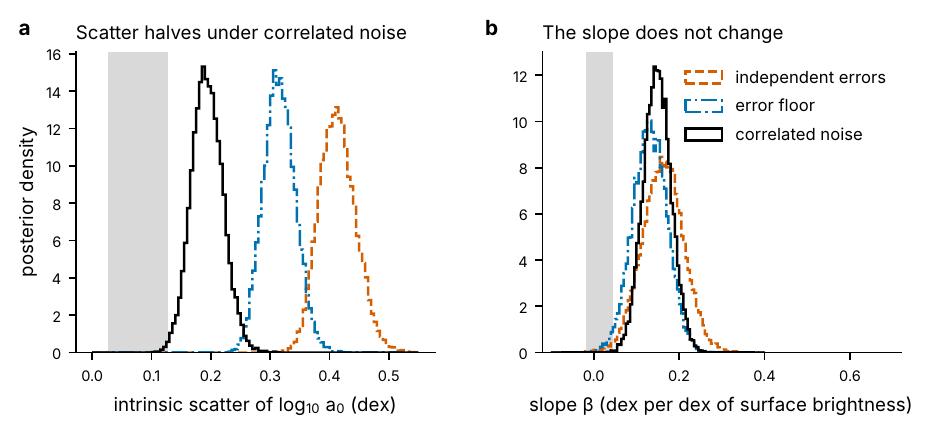}
\caption{Posterior densities of (a) the intrinsic scatter of $\log_{10}\azero$ and (b) its slope with surface brightness, for the three noise models. The grey band in (a) is the range of posterior medians recovered from the \nMgpGp{} universal-$\azero$ mocks fitted with correlated noise; in (b) it is the mean $\pm2$ standard deviations of the slope over the \nNullSlope{} mock runs without injected scatter. \label{fig:population}}
\end{figure*}

Table~\ref{tab:population} lists the population parameters and Figures~\ref{fig:a0sb} and \ref{fig:population} show the per-galaxy values and the posteriors.

With independent errors the analysis reproduces the earlier result. The per-galaxy medians of $\log_{10}\azero$ have a standard deviation of \sdmedInd{} dex, a constant fitted to the galaxies with 68\% half-widths below 0.3 dex has $\chi^2=\chiInd$ for \dofInd{} degrees of freedom, and the population model gives $\sigint=\sigInd$ dex (68\% interval \sigloInd--\sighiInd). Paper~I reported $\chi^2=3120$ for 120 degrees of freedom and an intrinsic scatter of 0.55 dex with a slightly different treatment.

The scatter depends on the noise model. It falls to \sigFloor{} dex with an error floor and to $\sigGp$ dex (68\% interval \sigloGp--\sighiGp) with correlated noise, and the corresponding $\chi^2$ of a constant falls to \chiGp{} for \dofGp{} degrees of freedom. The mock tests explain the difference: correlated noise of the fitted amplitude, analysed as independent, produces \sigminMgpInd--\sigmaxMgpInd{} dex of spurious scatter (Section~\ref{sec:validation}). The spread that has been read as evidence against a universal scale is therefore mostly a property of the independent-error likelihood.

It is not entirely so. The measured $\sigGp$ dex lies above the scatter recovered from each of the \nMgpGp{} universal-$\azero$ mocks (at most \sigmaxMgpGp{} dex) and within the range recovered from the mocks with 0.15 dex injected (\nInjAbove{} of \nMgpsGp{} are at or above it). Subtracting the median mock floor in quadrature gives \sigExcess{} dex. The condition set before the analysis for calling a universal scale supported, a 95\% upper limit on $\sigint$ inside the range of the universal-$\azero$ mocks, is not met: the limit is \signfGp{} dex. An outlier component does not change this; a mixture of the normal population with a uniform component assigns the latter a fraction of \foutGp{} and gives $\sigint=\sigGpOut$ dex.

\subsection{Dependence on surface brightness} \label{sec:trend}

The slope $\beta$ is positive under every noise model: $\betInd\pm\beterrInd$, $\betFloor\pm\beterrFloor$ and $\betGp\pm\beterrGp$ dex per dex of surface brightness for independent errors, the floor and correlated noise. The last value is \slopeSignif$\sigma$ from the distribution of slopes in the mocks, combining the two uncertainties in quadrature. It is stable under the choice of interpolating function ($\betSimple\pm\beterrSimple$ for the simple function, $\betStandard\pm\beterrStandard$ for the standard one), kernel, prior width and sample cuts (Appendix~\ref{app:robust}); the smallest value is $\betQone\pm\beterrQone$ for the \NQone{} galaxies with $Q=1$ and the largest $\betTrgb\pm\beterrTrgb$ for the \Ntrgb{} galaxies with distances from the tip of the red giant branch or Cepheids. The latter rules out distance errors as the main cause.

The trend is not uniform along the sequence (Table~\ref{tab:bins}). The \NlowSB{} galaxies with $\log_{10}\Sigma_{\rm eff}<1.5$ have a median per-galaxy $\azero$ of $\aLowSB\times\aunit$; the three intermediate bins lie between \aMidLo{} and \aMidHi; the \NhighSB{} galaxies above $10^3\,\Lsun\,\mathrm{pc^{-2}}$ have \aHighSB.

\begin{deluxetable}{ccccc}
\tablecaption{Per-galaxy quantities in bins of surface brightness \label{tab:bins}}
\tablehead{\colhead{$\log_{10}\Sigma_{\rm eff}$} & \colhead{Galaxies} & \colhead{$\azero$} & \colhead{Gas fraction} & \colhead{$\Upsilon_{\rm d}$}\\
\colhead{($\Lsun\,\mathrm{pc^{-2}}$)} & \colhead{} & \colhead{($\aunit$)} & \colhead{} & \colhead{at fixed $\azero$}}
\startdata
0--1.5 & 49 & 0.60 & 0.77 & 0.36 \\
1.5--2 & 28 & 1.08 & 0.58 & 0.51 \\
2--2.5 & 20 & 1.09 & 0.38 & 0.52 \\
2.5--3 & 35 & 0.98 & 0.17 & 0.39 \\
3--4 & 21 & 1.41 & 0.12 & 0.49 \\

\enddata
\tablecomments{Medians over the galaxies of each bin, correlated-noise fits. $\azero$ is from the free-$\azero$ fits. The gas fraction is $1.33M_{\rm HI}/(1.33M_{\rm HI}+0.5L_{[3.6]})$. The last column is the disk mass-to-light ratio from fits with $\azero$ fixed at $1.2\times\aunit$ and the prior on $\Upsilon_{\rm d}$ widened to 1 dex.}
\end{deluxetable}

\subsection{Can an external field or mass-to-light ratios absorb the trend?} \label{sec:efe}

In MOND an external field lowers the internal boost at low accelerations and acts most strongly on low-surface-brightness galaxies, so a field that is ignored could mimic a lower $\azero$ in exactly those galaxies. \citet{chae2020} reported its detection in SPARC.

With a free field strength $e$ for each galaxy (last row of Table~\ref{tab:population}) the scatter drops to $\sigEfe$ dex and the slope to $\betEfe\pm\beterrEfe$. This cannot be read as the field absorbing the trend, because the model is biased by its prior. Fitted to mocks with a universal $\azero=1.2\times\aunit$ and no external field, it returns $\azero$ of \azNulEfe{} $\times\,\aunit$, median fitted field strengths of \eMedNull{}, and slopes of \betmNulEfe: the flat prior on $e$ pulls the field up, $\azero$ rises to compensate, and the slope is displaced by about $\efeNullBias$. The slope measured in SPARC with a free field lies above that displaced null by nearly as much as the baseline slope lies above zero. The value of $\azero$ in that row is not a measurement, and \NfailEfe{} of its posteriors fall below the acceptance threshold.

A uniform field does not reproduce the data either. Mocks built with the external-field function and $e=0.03$ in every galaxy, fitted without a field, give $\azero$ of \azEfaSimple, scatter of \sigmEfaSimple{} dex and slopes of \betmEfaSimple. With $e=0.10$ they give scatter of \sigmEfbSimple{} dex and slopes of \betmEfbSimple, but $\azero$ falls to \azEfbSimple, far below the measured $\azSimple$ for the same function. Two realisations per recipe were run, so these are indications; a field strength that varies between galaxies with a population-level prior is not tested here.

Stellar mass-to-light ratios offer little room. With $\azero$ fixed at $1.2\times\aunit$ and the prior on $\Upsilon_{\rm d}$ widened to 1 dex, the fitted $\Upsilon_{\rm d}$ shows no trend with surface brightness (weighted slope $\upsSlope\pm\upsSlopeErr$ dex per dex). The lowest-surface-brightness bin has a median $\Upsilon_{\rm d}$ of \upsLow, and \fracUpsLow\% of its galaxies have medians below 0.25, but its median gas fraction is \gasFracLow{} (Table~\ref{tab:bins}), so the stellar disk has little leverage on the baryonic mass there.

\subsection{MOND against NFW haloes} \label{sec:modelcomp}

\begin{deluxetable*}{lccccccc}
\tablecaption{Comparison of fixed-$\azero$ MOND with NFW haloes under cosmological priors \label{tab:modelcomp}}
\tablehead{\colhead{} & \multicolumn{4}{c}{Bayes factor (\NgalBase{} galaxies)} & \multicolumn{3}{c}{Outer-third prediction (\Noos{} galaxies)}\\
\colhead{Noise model} & \colhead{MOND / NFW} & \colhead{$|\ln B|>5$} & \colhead{$|\ln B|<1$} & \colhead{Median $\ln B$} & \colhead{MOND / NFW} & \colhead{$|\Delta|>5$} & \colhead{Median $\Delta$}}
\startdata
Independent errors & 56 / 97 & 73 & 25 & $-2.3$ & 49 / 73 & 48 & $-0.7$ \\
Error floor & 69 / 84 & 44 & 37 & $-0.6$ & 53 / 69 & 27 & $-0.5$ \\
Correlated noise & 83 / 70 & 13 & 64 & $+0.1$ & 63 / 59 & 6 & $+0.0$ \\

\enddata
\tablecomments{$B$ is the ratio of marginal likelihoods, MOND over NFW. $\Delta$ is the difference in log predictive density of the outer third of the rotation curve given the inner two thirds. ``MOND / NFW'' counts the galaxies on either side of zero.}
\end{deluxetable*}

\begin{figure*}[t!]
\centering
\includegraphics[width=0.85\textwidth]{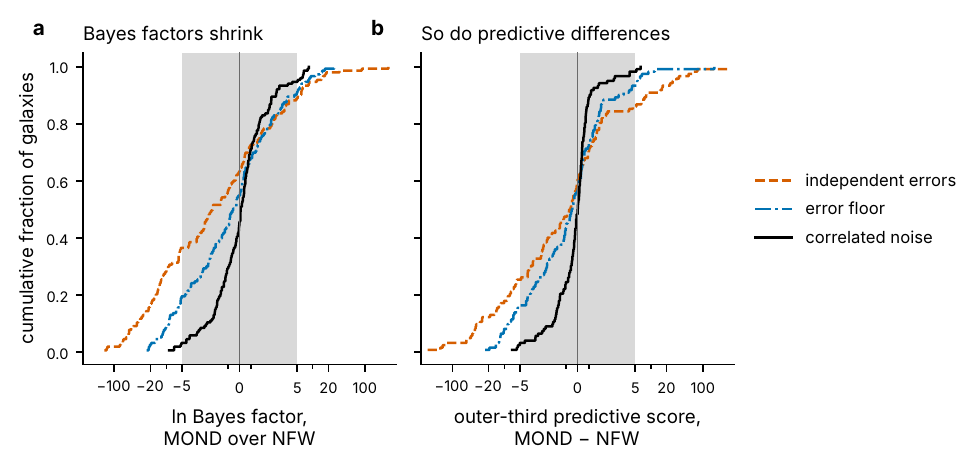}
\caption{Cumulative distributions over galaxies of (a) the logarithm of the Bayes factor of fixed-$\azero$ MOND over NFW and (b) the difference in log predictive density of the outer third of each rotation curve, for the three noise models. The grey band marks absolute values below 5. The horizontal axis is linear inside the band and logarithmic outside; values beyond $\pm300$ are drawn at $\pm300$. \label{fig:modelcomp}}
\end{figure*}

Table~\ref{tab:modelcomp} and Figure~\ref{fig:modelcomp} compare MOND at fixed $\azero$ with NFW haloes. With independent errors the haloes are preferred in \evNInd{} galaxies and MOND in \evMInd, and \evDecInd{} galaxies have $|\ln B|>5$. With correlated noise the split is \evNGp{} to \evMGp, only \evDecGp{} galaxies have $|\ln B|>5$, and \evUndGp{} have $|\ln B|<1$. The preferred model changes in \evFlips{} galaxies. The sum of $\ln B$ over the sample moves from $\evSumInd$ to $\evSumGp$.

Marginal likelihoods depend on prior volumes, so a test without that dependence was added: each model is fitted to the inner two thirds of the points and scored on the log predictive density of the outer third, for the \Noos{} galaxies with at least nine points. The pattern is the same. The number of galaxies with a difference above 5 falls from \oosDecInd{} with independent errors to \oosDecGp{} with correlated noise, where MOND predicts better in \oosMGp{} galaxies and NFW in \oosNGp.

Under a noise model that accommodates the correlations in the data, the SPARC rotation curves do not distinguish MOND at fixed $\azero$ from NFW haloes with cosmological priors, galaxy by galaxy. The verdicts obtained with independent errors, including the tallies of Paper~I, measure the misfit of smooth models to correlated residuals.

\section{Discussion} \label{sec:discussion}

\subsection{Relation to earlier work}

The dispute over a fundamental acceleration scale has been framed as one between flat priors with literal errors \citep{rodrigues2018,marra2020} and the tightness of the population relation \citep{mcgaugh2018,li2018}. \citet{li2021} argued that the formal errors cannot be taken literally. The present analysis makes that argument quantitative: a covariance between radii of a few $\kms$ over a few kpc, fitted to the data, is enough to generate a spurious spread of \sigminMgpInd--\sigmaxMgpInd{} dex in per-galaxy $\azero$ when it is ignored.

The value of $\azero$ at the mean surface brightness of the sample, $\azGp\times\aunit$ (\azloGp--\azhiGp), is lower than the canonical 1.2. This reflects the weighting and the trend, not an offset of the method: the population model weights galaxies nearly equally, and the faint ones prefer lower values. A single $\azero$ with no scatter, obtained from the product of the per-galaxy marginal likelihoods under correlated noise, is \aSingleSimpleGp{} for the simple function. \citet{desmond2023} obtained 1.07--1.13 for that function without an external field, from a joint fit over all points with independent errors, a slightly different sample and wider mass-to-light priors; the agreement is therefore indicative only, and under independent errors the same product gives \aSingleSimpleInd{} here.

For the halo comparison the conclusion matches that of \citet{chase2026} for cored against cuspy haloes, and extends it to MOND. It is also in line with the finding of \citet{smith2026} that uncertainties in distance and inclination increase the degeneracy between dark-matter models and MOND.

\subsection{Corrections to Paper~I}

Three statements of Paper~I do not hold. (i) The per-galaxy spread of $\azero$ was attributed to the degeneracy of $\azero$ with mass-to-light ratio and distance. A marginal posterior already contains that degeneracy, and the mocks show that a correctly specified analysis recovers no spurious scatter (Table~\ref{tab:mocks}, first rows). The spread comes mainly from treating correlated residuals as independent. (ii) The correlation with surface brightness was presented as the signature of that degeneracy. It persists under every noise model and is not produced by the method. (iii) The near-equal counts of galaxies preferring NFW or MOND were read as each description being right in a different regime. The preferences mostly disappear under correlated noise. The concentration--mass analysis of Paper~I is not revisited here; it used free halo parameters without a halo-mass prior and should be repeated with the priors of Section~\ref{sec:dynamics}.

\subsection{What the residual trend could be}

The data require either about 0.15--0.2 dex of galaxy-to-galaxy variation in the effective $\azero$, ordered with surface brightness, or a systematic effect of that size that the noise model does not capture. Several candidates can be named, and the present data do not decide between them.

The first is a bias in the rotation curves of faint dwarfs. In deep MOND $V^4\propto M_{\rm bar}\azero$, so velocities that are low by 10\% lower the inferred $\azero$ by 0.18 dex. Mock observations of simulated dwarfs show that tilted-ring modelling in the presence of non-circular motions and thick gas disks can misestimate the circular velocity substantially \citep{oman2019,roper2023}. The second is the baryonic mass: an overestimate of the gas mass or of the distance of gas-dominated dwarfs acts in the same direction, although the persistence of the slope in the subsample with accurate distances argues against the latter. The third is the mass-to-light ratio, which Section~\ref{sec:efe} disfavours for the faint galaxies; radially varying ratios of the kind used by \citet{varasteanu2025} could still matter for the bright end, where $\azero$ is high. The fourth is the shape of the interpolating function, since bright galaxies sample the transition regime and faint ones the deep regime; the slope is the same for the three functions tried here, but a wider family was not explored. The last is that $\azero$ is not universal at this level, which is what a dark-matter origin of the relation would allow.

\subsection{Limitations}

The correlated term is a single stationary kernel per galaxy, and its amplitude can absorb genuine model misfit; \citet{chase2026} treat their fitted values as upper limits for the same reason. The mock noise uses amplitudes fitted under the MOND model, which is partly circular. The correlated-noise method has a floor of up to \sigmaxMgpGp{} dex in recovered scatter, established from \nMgpGp{} realisations, which is too few for a tail probability. The external-field mocks have two realisations each. The per-galaxy posteriors come from importance sampling; under correlated noise the cross-check with an ensemble sampler covers \mcGpN{} galaxies. The algebraic MOND relation neglects the difference between modified-gravity and modified-inertia formulations for disks. Baryonic models are taken as published, without uncertainty in the shapes of $V_{\rm disk}$ and $V_{\rm gas}$.

\section{Conclusions} \label{sec:conclusions}

The SPARC rotation curves were fitted with a free acceleration scale under independent errors, an error floor and correlated noise, and the population of per-galaxy scales was modelled hierarchically, with mock data to calibrate the method.

\begin{enumerate}
\item Correlated residuals are present, with typical amplitude $\ampMed\,\kms$ and length \ellMed{} kpc.
\item The intrinsic scatter of $\log_{10}\azero$ falls from \sigInd{} dex (independent errors) to \sigGp{} dex (correlated noise). Ignoring correlations of the fitted size produces \sigminMgpInd--\sigmaxMgpInd{} dex of spurious scatter in mocks with a universal scale.
\item A residual scatter remains that exceeds all \nMgpGp{} universal-$\azero$ mocks and matches mocks with 0.15 dex injected.
\item $\azero$ rises with surface brightness, $\beta=\betGp\pm\beterrGp$, at \slopeSignif$\sigma$ from the mocks. Galaxies with $\log_{10}\Sigma_{\rm eff}<1.5$ have a median $\azero$ of $\aLowSB\times\aunit$.
\item Neither a uniform nor a free per-galaxy external field accounts for the scatter and slope, and the faint galaxies are too gas rich for the stellar mass-to-light ratio to do so.
\item Under correlated noise only \evDecGp{} of \NgalBase{} galaxies have a decisive Bayes factor between MOND and NFW haloes, against \evDecInd{} under independent errors; out-of-sample predictions agree.
\end{enumerate}

Per-galaxy tests of a universal acceleration scale, and galaxy-by-galaxy contests between MOND and dark-matter haloes, should not be run with independent errors. With correlated noise the question becomes one of a 0.15--0.2 dex effect ordered with surface brightness, which is of the size of known systematics in the rotation curves of faint dwarfs.

\section*{Acknowledgments}

This work used the SPARC database, compiled by F.~Lelli, S.~S.~McGaugh and J.~M.~Schombert, and the observations collected in it.

\software{NumPy, SciPy, pandas, Matplotlib, emcee \citep{foreman2013}}

\section*{Data availability}

The SPARC data are public (\url{http://astroweb.case.edu/SPARC/}). The code that produces every number, table and figure of this paper, with fixed random seeds and pinned package versions, and the per-galaxy results in machine-readable form, are archived on Zenodo \citep{dasilva2026code}.

\appendix

\section{Robustness} \label{app:robust}

\begin{figure*}[t!]
\centering
\includegraphics[width=0.9\textwidth]{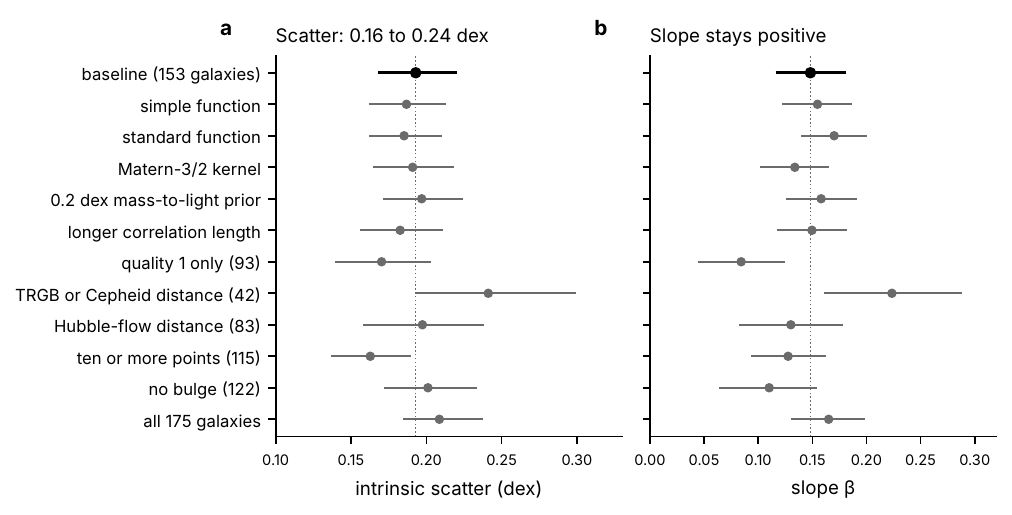}
\caption{(a) Intrinsic scatter and (b) slope with surface brightness for variants of the correlated-noise analysis and for subsamples (number of galaxies in parentheses). Points are posterior medians with 68\% intervals; the dotted lines mark the baseline values. \label{fig:variants}}
\end{figure*}

Figure~\ref{fig:variants} shows the intrinsic scatter and slope under variations of the baseline correlated-noise analysis: the simple and standard interpolating functions; a Mat\'ern-3/2 kernel in place of the squared exponential; a prior of 0.2 dex on the mass-to-light ratios; an upper bound on the correlation length of twice the last radius; and subsamples by quality flag, distance method, number of points and presence of a bulge, as well as all \NgalAll{} galaxies. The scatter stays between \sigRobMin{} and \sigRobMax{} dex and the slope between $+\betRobMin$ and $+\betRobMax$.

\bibliography{refs}{}

\begin{thebibliography}{}
\expandafter\ifx\csname natexlab\endcsname\relax\def\natexlab#1{#1}\fi
\providecommand{\url}[1]{\href{#1}{#1}}
\providecommand{\dodoi}[1]{doi:~\href{http://doi.org/#1}{\nolinkurl{#1}}}
\providecommand{\doeprint}[1]{\href{http://ascl.net/#1}{\nolinkurl{http://ascl.net/#1}}}
\providecommand{\doarXiv}[1]{\href{https://arxiv.org/abs/#1}{\nolinkurl{https://arxiv.org/abs/#1}}}

\bibitem[{Chae {et~al.}(2020)Chae, Lelli, Desmond, McGaugh, Li, \&
  Schombert}]{chae2020}
Chae, K.-H., Lelli, F., Desmond, H., {et~al.} 2020, ApJ, 904, 51,
  \dodoi{10.3847/1538-4357/abbb96}

\bibitem[{Chang \& Zhou(2019)}]{chang2019}
Chang, Z., \& Zhou, Y. 2019, MNRAS, 486, 1658, \dodoi{10.1093/mnras/stz961}

\bibitem[{Chase {et~al.}(2026)Chase, Dado, Harborne, \& Oman}]{chase2026}
Chase, H., Dado, D., Harborne, K.~E., \& Oman, K.~A. 2026, MNRAS, 549, stag981,
  \dodoi{10.1093/mnras/stag981}

\bibitem[{da~Silva(2026{\natexlab{a}})}]{dasilva2026}
da~Silva, M. 2026{\natexlab{a}}, arXiv e-prints.
\newblock \doarXiv{2610.05871}

\bibitem[{da~Silva(2026{\natexlab{b}})}]{dasilva2026code}
---. 2026{\natexlab{b}}, Code and results for: One acceleration scale under
  correlated rotation-curve noise, 1.0.0,  Zenodo,
  \dodoi{10.5281/zenodo.25258895}

\bibitem[{Desmond(2023)}]{desmond2023}
Desmond, H. 2023, MNRAS, 526, 3342, \dodoi{10.1093/mnras/stad2762}

\bibitem[{Dutton \& Macci{\`o}(2014)}]{dutton2014}
Dutton, A.~A., \& Macci{\`o}, A.~V. 2014, MNRAS, 441, 3359

\bibitem[{Famaey \& Binney(2005)}]{famaey2005}
Famaey, B., \& Binney, J. 2005, MNRAS, 363, 603

\bibitem[{Famaey \& McGaugh(2012)}]{famaey2012}
Famaey, B., \& McGaugh, S.~S. 2012, LRR, 15, 10

\bibitem[{Foreman-Mackey {et~al.}(2013)Foreman-Mackey, Hogg, Lang, \&
  Goodman}]{foreman2013}
Foreman-Mackey, D., Hogg, D.~W., Lang, D., \& Goodman, J. 2013, PASP, 125, 306

\bibitem[{Hogg {et~al.}(2010)Hogg, Myers, \& Bovy}]{hogg2010}
Hogg, D.~W., Myers, A.~D., \& Bovy, J. 2010, ApJ, 725, 2166.
\newblock \doarXiv{1008.4146}

\bibitem[{Kroupa {et~al.}(2018)Kroupa, Banik, Haghi, Zonoozi, Dabringhausen,
  Javanmardi, M{\"u}ller, Wu, \& Zhao}]{kroupa2018}
Kroupa, P., Banik, I., Haghi, H., {et~al.} 2018, NatAs, 2, 925

\bibitem[{Lelli {et~al.}(2016)Lelli, McGaugh, \& Schombert}]{lelli2016}
Lelli, F., McGaugh, S.~S., \& Schombert, J.~M. 2016, AJ, 152, 157

\bibitem[{Lelli {et~al.}(2017)Lelli, McGaugh, Schombert, \&
  Pawlowski}]{lelli2017}
Lelli, F., McGaugh, S.~S., Schombert, J.~M., \& Pawlowski, M.~S. 2017, ApJ,
  836, 152

\bibitem[{Li {et~al.}(2018)Li, Lelli, McGaugh, \& Schombert}]{li2018}
Li, P., Lelli, F., McGaugh, S., \& Schombert, J. 2018, A\&A, 615, A3,
  \dodoi{10.1051/0004-6361/201732547}

\bibitem[{Li {et~al.}(2020)Li, Lelli, McGaugh, \& Schombert}]{li2020}
---. 2020, ApJS, 247, 31.
\newblock \doarXiv{2001.10538}

\bibitem[{Li {et~al.}(2021)Li, Lelli, McGaugh, Schombert, \& Chae}]{li2021}
Li, P., Lelli, F., McGaugh, S., Schombert, J., \& Chae, K.-H. 2021, A\&A, 646,
  L13, \dodoi{10.1051/0004-6361/202040101}

\bibitem[{Marra {et~al.}(2020)Marra, Rodrigues, \& de~Almeida}]{marra2020}
Marra, V., Rodrigues, D.~C., \& de~Almeida, {\'A}. O.~F. 2020, MNRAS, 494,
  2875.
\newblock \doarXiv{2002.03946}

\bibitem[{McGaugh {et~al.}(2016)McGaugh, Lelli, \& Schombert}]{mcgaugh2016}
McGaugh, S.~S., Lelli, F., \& Schombert, J.~M. 2016, PhRvL, 117, 201101.
\newblock \doarXiv{1609.05917}

\bibitem[{McGaugh {et~al.}(2018)McGaugh, Li, Lelli, \& Schombert}]{mcgaugh2018}
McGaugh, S.~S., Li, P., Lelli, F., \& Schombert, J.~M. 2018, NatAs, 2, 924

\bibitem[{Milgrom(1983)}]{milgrom1983}
Milgrom, M. 1983, ApJ, 270, 365

\bibitem[{Moster {et~al.}(2013)Moster, Naab, \& White}]{moster2013}
Moster, B.~P., Naab, T., \& White, S. D.~M. 2013, MNRAS, 428, 3121,
  \dodoi{10.1093/mnras/sts261}

\bibitem[{Navarro {et~al.}(1997)Navarro, Frenk, \& White}]{navarro1997}
Navarro, J.~F., Frenk, C.~S., \& White, S. D.~M. 1997, ApJ, 490, 493

\bibitem[{Oman {et~al.}(2019)Oman, Marasco, Navarro, Frenk, Schaye, \&
  Ben{\'\i}tez-Llambay}]{oman2019}
Oman, K.~A., Marasco, A., Navarro, J.~F., {et~al.} 2019, MNRAS, 482, 821,
  \dodoi{10.1093/mnras/sty2687}

\bibitem[{Oman \& Riley(2024)}]{oman2024}
Oman, K.~A., \& Riley, A.~H. 2024, arXiv e-prints.
\newblock \doarXiv{2404.03726}

\bibitem[{Posti(2022)}]{posti2022}
Posti, L. 2022, RNAAS, 6, 233.
\newblock \doarXiv{2211.06460}

\bibitem[{Rodrigues {et~al.}(2018)Rodrigues, Marra, del Popolo, \&
  Davari}]{rodrigues2018}
Rodrigues, D.~C., Marra, V., del Popolo, A., \& Davari, Z. 2018, NatAs, 2, 668

\bibitem[{Roper {et~al.}(2023)Roper, Oman, Frenk, Ben{\'\i}tez-Llambay,
  Navarro, \& Santos-Santos}]{roper2023}
Roper, F.~A., Oman, K.~A., Frenk, C.~S., {et~al.} 2023, MNRAS, 521, 1316,
  \dodoi{10.1093/mnras/stad549}

\bibitem[{Smith {et~al.}(2026)Smith, Shankar, Jeong, Menci, Lapi, Fu, Dai,
  Bernardi, Di~Cintio, Puglisi, Belyaev, Ulbricht, \&
  Fuentes-Guridi}]{smith2026}
Smith, A., Shankar, F., Jeong, D., {et~al.} 2026, arXiv e-prints.
\newblock \doarXiv{2610.33157}

\bibitem[{V{\u{a}}r{\u{a}}{\c{s}}teanu
  {et~al.}(2025)V{\u{a}}r{\u{a}}{\c{s}}teanu, Jarvis, Ponomareva, Desmond,
  Heywood, Yasin, Maddox, Glowacki, Maksymowicz-Maciata, Mancera~Pi{\~n}a, \&
  Pan}]{varasteanu2025}
V{\u{a}}r{\u{a}}{\c{s}}teanu, A.~A., Jarvis, M.~J., Ponomareva, A.~A., {et~al.}
  2025, MNRAS, 541, 2366, \dodoi{10.1093/mnras/staf1079}

\end{thebibliography}
\bibliographystyle{aasjournal}

\end{document}